\documentclass[twocolumn]{USG}

\usepackage{amsmath}
\usepackage{bm}

\graphicspath{{./fig/}{./images/}}

\articletype{RESEARCH ARTICLE}

\journal{Preprint}
\volume{}
\copyyear{2026}
\startpage{1}
\makeatletter
\historydates{}
\patchcmd{\@maketitle}{\includegraphics[width=26.5mm]{Wiley_logo.eps}}{}{}{\PatchFailedA}
\patchcmd{\@maketitle}{\includegraphics[width=56mm]{allergy.eps}}{}{}{\PatchFailedB}
\def\oddfoot@titlepage@info{%
  \vbox{\hsize\textwidth\noindent\rule{\textwidth}{.5\p@}\par\vskip2\p@
  {\fontsize{7}{8}\selectfont\noindent This is a preprint of a manuscript submitted to \textit{Asian Journal of Control}.\hfill\thepage\ of \@LastPg}}}
\makeatother

\begin{document}

\title{Privacy-Preserving Control of Vehicle Platoon Target State Using Encryption and Information Separation}

\author[1]{Takeshi Hyodo}
\author[2]{Kenji Sawada}[https://orcid.org/0000-0001-8935-0434]
\author[3]{Yohei Watanabe}[https://orcid.org/0000-0003-4028-8603]
\author[4]{Mitsugu Iwamoto}[https://orcid.org/0000-0003-1092-8489]

\authormark{HYODO \textsc{et al.}}
\titlemark{PRIVACY-PRESERVING CONTROL OF VEHICLE PLATOON TARGET STATE}

\address[1]{\orgdiv{Department of Mechanical and Intelligent Systems Engineering, }\orgname{The University of Electro-Communications, }%
\orgaddress{\street{1-5-1 Chofugaoka, }\city{Chofu, }\state{Tokyo }\postcode{182-8585, }\country{Japan}}}

\address[2]{\orgdiv{Department of Mechanical Engineering, }\orgname{The University of Osaka, }%
\orgaddress{\street{2-1 Yamadaoka, }\city{Suita, }\state{Osaka }\postcode{565-0871, }\country{Japan}}}

\address[3]{\orgdiv{Department of Informatics, Graduate School of Informatics and Engineering, }\orgname{The University of Electro-Communications, }%
\orgaddress{\street{1-5-1 Chofugaoka, }\city{Chofu, }\state{Tokyo }\postcode{182-8585, }\country{Japan}}}

\address[4]{\orgdiv{Graduate School of Informatics and Engineering, }\orgname{The University of Electro-Communications, }%
\orgaddress{\street{1-5-1 Chofugaoka, }\city{Chofu, }\state{Tokyo }\postcode{182-8585, }\country{Japan}}}

\corres{Kenji Sawada, Department of Mechanical Engineering, The University of Osaka, 2-1 Yamadaoka, Suita, Osaka 565-0871, Japan (\email{knj.sawada@mech.eng.osaka-u.ac.jp})}

\fundingInfo{Japan Society for the Promotion of Science, Grant/Award Numbers: 22H01636; 23K03915; 22H00519; 22H01509; JP19H02158; Japan Science and Technology Agency, CREST, Grant/Award Numbers: JPMJCR23M2; JPMJCR23M4}


\abstract[Abstract]{
In vehicle platoon control, cybersecurity measures are becoming increasingly important. In an intelligent transportation system (ITS) based on vehicle-to-everything (V2X) communication, an attacker may estimate vehicle states by eavesdropping on communication between the infrastructure and the platoon or on vehicle-to-vehicle (V2V) communication within the platoon. The estimated information may then facilitate data-spoofing attacks. This study proposes a countermeasure combining encryption with information separation. Encryption is applied to the relatively infrequent communication between the infrastructure and the platoon. For the more frequent V2V communication, where continuous encryption is difficult to implement, the proposed platoon control algorithm uses state decomposition to separate externally shared information from internally processed information. We prove that the resulting closed-loop system is exponentially stable and that the target inter-vehicle distance, designated as private information, is undetectable by an attacker eavesdropping on the V2V communication of any single vehicle. Numerical experiments show that the platoon velocity and inter-vehicle distances converge to their target values, even after the target values are changed, while the private state remains protected. The proposed method therefore achieves both stable platoon formation and privacy preservation without encrypting the more frequent V2V communication.
}

\maketitle

\section{Introduction}\label{sec:intro}
Advanced Driver Assistance Systems (ADAS), such as Adaptive Cruise Control (ACC), Lane Departure Prevention (LDP), Lane Centering Control (LCC), and Lane Keeping Assist (LKA) systems, are becoming increasingly common \cite{adas}. ACC controls the engine throttle, brakes, and motor torque to maintain an appropriate following distance based on the velocity of the preceding vehicle. As a result, the driver does not need to operate the pedals frequently, which reduces driving fatigue \cite{pedal}. Cooperative Adaptive Cruise Control (CACC) \cite{cacc} enhances safety and allows shorter inter-vehicle distances than ACC by using Vehicle-to-Vehicle (V2V) communication \cite{v2v}. Platoon control \cite{shagun} enables a group of vehicles equipped with CACC to travel in formation using V2V communication.

The application of Intelligent Transportation Systems (ITS) \cite{ITS} using Vehicle-to-Everything (V2X) communication to platoon control is expected. ITS aims to improve safety, efficiency, and comfort through information exchange among vehicles and between vehicles and infrastructure, thereby supporting autonomous driving and cooperative transportation systems. However, ITS environments involve security risks, such as eavesdropping and data-spoofing attacks by attackers outside the platoon \cite{MaaS,VANET}. For example, an attacker can transmit false vehicle-state information to other vehicles in the platoon or to the ITS in a false-data-injection (FDI) attack, potentially affecting the behavior of the vehicles in the platoon. A method for detecting radar-spoofing attacks against autonomous vehicles using V2V communication is proposed in \cite{spoofing}. A distributed data-driven control approach for ensuring safety when a platoon is exposed to FDI attacks is introduced in \cite{DDDC}. A control model that maintains both stability and safety while accounting for communication failures and delays caused by cyberattacks is presented in \cite{DWOC}. Privacy preservation in cooperative control has also been studied extensively. For average consensus, noise-injection-based approaches \cite{PPAC} and homomorphic-encryption-based approaches \cite{SPPC} have been proposed to prevent the disclosure of agent states. For platoon control, privacy-preserving schemes based on dynamic encryption of V2V data \cite{PPPC} and observer-based privacy-preserving transmission for heterogeneous platoons \cite{PPCC} have been developed. More recently, a differential-privacy-based encoding--decoding mechanism co-designed with a practical spacing policy and a distributed observer has been proposed to protect both the initial vehicle states and the V2V data broadcast within a platoon \cite{DPPSP}. The authors' previous study \cite{GCCE} applies state-decomposition-based privacy-preserving average-consensus control \cite{PPACSD,PPRC} to platoon control to prevent attackers outside a CACC-based platoon from estimating the platoon states by eavesdropping.

This study focuses on preventing eavesdropping in an ITS that uses both V2X communication between the ITS and the platoon and V2V communication among the vehicles in the platoon. Countermeasures based on encryption and information separation are proposed. Encryption is applied to the V2X communication between the ITS and the vehicles in the platoon. For V2V communication, encryption is more difficult because data are exchanged more frequently. Therefore, a platoon control algorithm is designed to prevent eavesdropping by separating externally shared data from internally processed data. ElGamal encryption, which has homomorphic properties, is used for the V2X communication between the ITS and the platoon, allowing computations to be performed on encrypted data. For V2V communication, the vehicle-state information is decomposed into externally shared and internally processed data using state decomposition. A platoon control protocol is then designed to protect the inter-vehicle distance states while controlling both vehicle velocity and inter-vehicle distance. In this study, privacy preservation means that an external attacker eavesdropping on V2V communication cannot estimate the target states of the vehicles in the platoon. A platoon control algorithm satisfying this definition of privacy preservation is constructed.

The state decomposition mechanism in this study is applied to tracking control laws for two states: inter-vehicle distance and vehicle velocity. In contrast, the previous research \cite{PPRC} applies the state decomposition mechanism to a tracking control law for the average of a single agent state. The novelty of this study lies in applying the state decomposition mechanism to tracking control laws involving two states. Consequently, the convergence conditions and privacy-performance evaluation methods used in \cite{PPRC} cannot be directly applied to the problem considered in this study, and new analysis is required.

This study also extends the authors' preliminary conference work \cite{GCCE}, which proposed a state-decomposition-based consensus protocol considering vehicle velocity and inter-vehicle distance to protect each vehicle's reference velocity from eavesdroppers in a traffic-signal-control environment using V2X communication. However, \cite{GCCE} presented only the protocol construction and a constructive argument for privacy preservation. It did not establish the stability of the decomposed system or verify convergence to the correct target values. These issues were left for future work because the decomposed states were reported to deviate from the group reference average. In contrast, the present study treats the target inter-vehicle distance as private information in an ITS setting that combines V2X encryption and V2V state decomposition. It proves the exponential stability of the decomposed platoon system and its convergence to the correct target states. It also proves privacy preservation using an undetectability argument based on unobservability and validates the proposed method through numerical experiments.

The remainder of this paper is organized as follows. Section~\ref{sec:pre} summarizes the algebraic graph theory, platoon control algorithm, ElGamal encryption scheme, and Lyapunov solution used in this study. Section~\ref{sec:proposed} formulates the problem, constructs the proposed privacy-preserving platoon control algorithm, and proves its exponential stability and privacy-preserving performance. Section~\ref{sec:numerical} presents the numerical results, and Section~\ref{sec:conclusion} concludes the paper.

\textbf{Notation:} 
For a matrix $M$, $M^\top$ denote its transpose. 
For a square matrix $S$, \( \lambda_{\min }(S) \) denotes its minimum eigenvalue.
$\mathbf{I}$ is the identity matrix of proper size, and $\mathbf{0}$ is a matrix with all zeros of proper size.
For a symmetric matrix $X$, the notation 
$X \succ 0$ ($X \succeq 0$) and $X \prec 0$ ($X \preceq 0$) 
means that $X$ is positive (semi) definite and negative (semi) definite, respectively.
\( \mathbb{R} \) (\( \mathbb{R}_+ \)) and \( \mathbb{Z} \) denote the sets of (positive) real numbers and integers, respectively. The set of $n\times m$ real matrices is denoted by $\mathbb{R}^{n\times m}$. 
For a vector $x$, $\|x\|$ denotes its Euclidean norm. 
As subsets of \( \mathbb{Z} \), \( \mathbb{Z}^{+} \) represents the set of non-negative integers, \( \mathbb{Z}_n \) denotes the residue class modulo a natural number \( n \), defined as \( \mathbb{Z}_n = \{0,1, \dots, n-1\} \), and \( \mathbb{Z}_n^{\times} \) represents the set of elements in \( \mathbb{Z}_n \) that are coprime to \( n \). The set of plaintexts is denoted as \( \mathcal{M} \), and the set of ciphertexts as \( \mathcal{C} \).

\section{Preliminaries}\label{sec:pre}
\subsection{Algebraic graph theory}
In this section, we explain the algebraic graph theory used to represent the vehicle platoon \cite{Platoon}. A network consisting of \( N \) nodes is modeled as a graph \( G=(V,\mathcal{E},A) \), where \( V=\{v_1,v_2,\dots,v_N\} \) is the set of nodes, \( \mathcal{E} \subseteq V \times V \) is the set of edges, and \( A = [a_{ij}] \) is the adjacency matrix representing the coupling weights. If \( \{v_i,v_j\} \in \mathcal{E} \), then \( a_{ij} > 0 \); otherwise, \( a_{ij} = 0 \). The set of neighboring agents of node \( v_i \) is denoted as \( \mathcal{N}_i = \left\{ v_j \in V \mid (v_i, v_j) \in \mathcal{E} \right\} \). In this study, we assume an undirected graph, implying \( a_{ij} = a_{ji} \).

The Laplacian matrix \( \mathbf{L} = [l_{ij}] \) of the weighted graph \( G \) is defined as follows:
\begin{equation}
l_{ij} = \begin{cases}
\sum_{k=1, k \neq i}^{N} a_{ik}, & i = j, \\
-a_{ij}, & i \neq j.
\end{cases}
\end{equation}

In a vehicle platoon, each vehicle is treated as a node, and the communication topology among vehicles is represented by the weighted graph \( G \).

\subsection{Vehicle platoon control algorithm}
In this study, we consider a platoon consisting of \( N \) following vehicles and one virtual leading vehicle \cite{Platoon}. The continuous-time dynamics of the virtual leading vehicle are modeled as follows:
\begin{equation}
\dot{x}_L(t) = v_L(t),
\end{equation}
where \( x_L(t)\in\mathbb{R} \) is the position of the virtual leading vehicle, and \( v_L(t)\in\mathbb{R} \) is its velocity. The continuous-time dynamics of the \( i \)-th vehicle (\( i=1,2,\dots,N \)) in the platoon are given by:
\begin{equation}
\left\{
\begin{array}{l}
\dot{x}_i(t) = v_i(t), \\
\dot{v}_i(t) = u_i(t),
\end{array}
\right.\label{model}
\end{equation}
where \( x_i(t)\in\mathbb{R} \) is the position of the \( i \)th vehicle, \( v_i(t)\in\mathbb{R} \) is its velocity, and \( u_i(t)\in\mathbb{R} \) is the control input for velocity regulation. In this study, we assume that the control system is designed to allow velocity regulation. The following definition is provided for the platoon control algorithm.

\begin{definition}[\cite{Platoon}]\label{def:platoon}
A platoon of vehicles is formed if the following conditions are satisfied for any initial conditions:
\begin{equation}
\begin{aligned}
& \lim _{t \rightarrow \infty} \left\| x_i(t) - x_j(t) \right\| = R_{ij}, \\
& \lim _{t \rightarrow \infty} \left\| x_i(t) - x_L(t) \right\| = R_{iL}, \\
& \lim _{t \rightarrow \infty} \left\| v_i(t) - v_L(t) \right\| = 0.
\end{aligned}
\end{equation}
Here, \( i \) and \( j \) denote the \( i \)-th and \( j \)-th vehicles, respectively, while \( L \) represents the virtual leading vehicle. \( R_{ij}\in\mathbb{R}_+ \) denotes the desired inter-vehicle distance between the \( i \)-th and \( j \)-th vehicles.
\end{definition}

To achieve Definition~\ref{def:platoon}, the control input for the \( i \)-th vehicle is given as:
\begin{equation}
\begin{aligned}
u_i(t) = & -\sum_{j \in \mathcal{N}_i} a_{ij} \left[ \left( x_i(t) - x_j(t) + R_{ij} \right) + g_1 \left( v_i(t) - v_j(t) \right) \right]\\
&- g_2 \left[ \left( x_i(t) - x_L(t) + R_{iL} \right) + g_3 \left( v_i(t) - v_L(t) \right) \right].
\end{aligned} \label{input}
\end{equation}
Here, \( g_2\in\mathbb{R} \) is the coupling weight with the virtual leading vehicle, which takes a positive value if information from the virtual leading vehicle is received, and 0 otherwise. The parameters \( g_1 > 0 \) and \( g_3 > 0 \) are control gains. By substituting \eqref{input} into \eqref{model}, the platoon control system can be rewritten as follows:
\begin{align}
&\dot{x}_i(t) = v_i(t),\label{platoon1}\\
&\begin{aligned}
\dot{v}_i(t) =&  - \sum_{j \in \mathcal{N}_i} a_{ij} \left[ g_1 \left( v_i(t) - v_j(t) \right) + \left( x_i(t) - x_j(t) + R_{ij} \right) \right] \\
 &-g_2\left[ \left( x_i(t) - x_L(t) + R_{iL} \right) + g_3 \left( v_i(t) - v_L(t) \right) \right]. \label{platoon2}
\end{aligned}
\end{align}

\subsection{ElGamal encryption}
In this section, we describe the ElGamal encryption scheme, which is homomorphic with respect to multiplication \cite{ElGamal}. The ElGamal encryption algorithm \( \mathcal{E} \) is described as follows:

\begin{itemize}
    \item \textbf{Gen}$(1^k) = (k_p, k_s)$: Given an input of a \( k \)-bit binary sequence, the algorithm generates a public key \( k_p=(\mathbb{G}, g, h, q) \) and a private key \( k_s = s \). Here, \( q \) is a prime number of \( k \) bits, and \( p = 2q+1 \) is also a prime (a Sophie Germain prime). The generator \( g \in [2, p-2] \) satisfies \( g^q \bmod p = 1 \), and the private key \( s \) is randomly selected from \( \mathbb{Z}_q \). The public component \( h \) is computed as \( h = g^s \bmod p \). Additionally, \( r \) is a random number drawn from \( \mathbb{Z}_q \), and \( \mathbb{G} \) is a cyclic group \( \langle g \rangle \) with generator \( g \). The plaintext space is defined as \( \mathcal{M} = \mathbb{G} \).

    \item \textbf{Enc}$(k_p, m) : \mathcal{M} \rightarrow \mathcal{C}$: Given the public key \( k_p \), this function encrypts a plaintext \( m \in \mathcal{M} \).
\begin{equation}
\begin{aligned}
C=\left(c_1, c_2\right) & =\operatorname{Enc}\left(k_p, m\right)  =\left(g^r \bmod p, m h^r \bmod p\right).
\end{aligned}\label{Gen}
\end{equation}
Here, \( r \) is a randomly chosen number from \( \mathbb{Z}_q \) for each encryption operation.

    \item \textbf{Dec}$(k_s, C) : \mathcal{C} \rightarrow \mathcal{M}$: Given the public key \( k_p \) and private key \( k_s \), this function decrypts a ciphertext \( C \in \mathcal{C} \).
    \begin{equation*}
m^{\prime}=\operatorname{Dec}\left(k_s, C\right)=c_2\left(c_1^s\right)^{-1} \quad \bmod p.
\end{equation*}
If the ciphertext \( C \) was generated using \eqref{Gen}, then
\begin{equation}
\begin{aligned}
m^{\prime}=\operatorname{Dec}\left(k_s, C\right) & =c_2\left(c_1^s\right)^{-1} \bmod p \\
& =m h^r(g^{r s})^{-1}=m g^{r s} g^{-r s}=m
\end{aligned}\label{DecExact}
\end{equation}
holds, ensuring correct decryption.
\end{itemize}

Next, we define homomorphic encryption.

\begin{definition}[\cite{ElGamal}]\label{def:homo}
A public key encryption scheme \( \mathcal{E} = (\text{Gen}, \text{Enc}, \text{Dec}) \) is called a homomorphic encryption scheme if it satisfies the following three conditions:
\begin{enumerate}
    \item The plaintext space \( \mathcal{M} \) with operation \( \bullet \) and the ciphertext space \( \mathcal{C} \) with operation \( * \) form groups.
    \item Any element in the plaintext space is mapped to an element in the ciphertext space, i.e., \( \operatorname{Enc}(k_p, m) \in \mathcal{C}, \forall m \in \mathcal{M} \).
    \item For any two plaintexts \( m_1, m_2 \in \mathcal{M} \), with corresponding ciphertexts \( C_1, C_2 \), the relation \( \operatorname{Enc}\left(k_p, m_1 \bullet m_2\right)=C_1 * C_2 \) holds.
\end{enumerate}
\end{definition}

Definition~\ref{def:homo} implies that in a homomorphic encryption scheme, the ciphertext corresponding to the result of an operation on plaintexts, \( \operatorname{Enc}(m_1 \bullet m_2) \), can be computed directly from the ciphertexts \( C_1 \) and \( C_2 \), without requiring decryption.

ElGamal encryption is homomorphic with respect to multiplication. Given plaintexts \( m_1, m_2 \in \mathcal{M} \) and their corresponding ciphertexts \( C_1=\left(c_{11}, c_{12}\right) \) and \( C_2=\left(c_{21}, c_{22}\right) \), the following relation holds:
\begin{equation*}
\operatorname{Enc}\left(k_p, m_1 m_2\right)=C_1 \times_e C_2 \quad \bmod p.
\end{equation*}
Here, \( \times_e \) denotes the Hadamard product.

\subsection{Lyapunov solution of the system matrix with matrix characteristics}
In this section, we describe a solution to the Lyapunov inequality for continuous-time systems \cite{DVDFB}. Consider the system matrix \( A \) given by:
\begin{equation*}
A=\left[\begin{array}{cc}
\mathbf{0} & \mathbf{I} \\
-K_c & -D_c
\end{array}\right],
\end{equation*}
where
\begin{equation*}
0\prec D_c=D_c^{\top}\in \mathbb{R}^{n\times n}, \quad 0\prec K_c=K_c^{\top}\in \mathbb{R}^{n\times n}.
\end{equation*}

\begin{lemma}\label{lem:lyap}
One solution to the Lyapunov inequality \( X A + A^\top X \prec 0 \) is given by:
\begin{equation*}
X=\left[\begin{array}{cc}
K_c+\varepsilon D_c & \varepsilon \mathbf{I} \\
\varepsilon \mathbf{I} & \mathbf{I}
\end{array}\right]\succ 0,
\end{equation*}
where \( \varepsilon \in\mathbb{R} \) is an arbitrary constant satisfying
\begin{equation*}
0<\varepsilon<\lambda_{\min }\left(D_c\right).
\end{equation*}
\end{lemma}

Lemma~\ref{lem:lyap} is a specialization of the result in \cite{DVDFB}, which considers second-order systems with a general mass matrix and a gyroscopic (skew-symmetric) damping component, to the case where the mass matrix is the identity and the gyroscopic term is absent. In this case, the upper bound of the scalar parameter given in \cite{DVDFB} reduces to \( \lambda_{\min }\left(D_c\right) \).

\section{Privacy-Preserving Vehicle Platoon Control}\label{sec:proposed}
\subsection{Problem setting}\label{sec:problem}
\begin{figure}[t]
\centering
\includegraphics[width=\columnwidth]{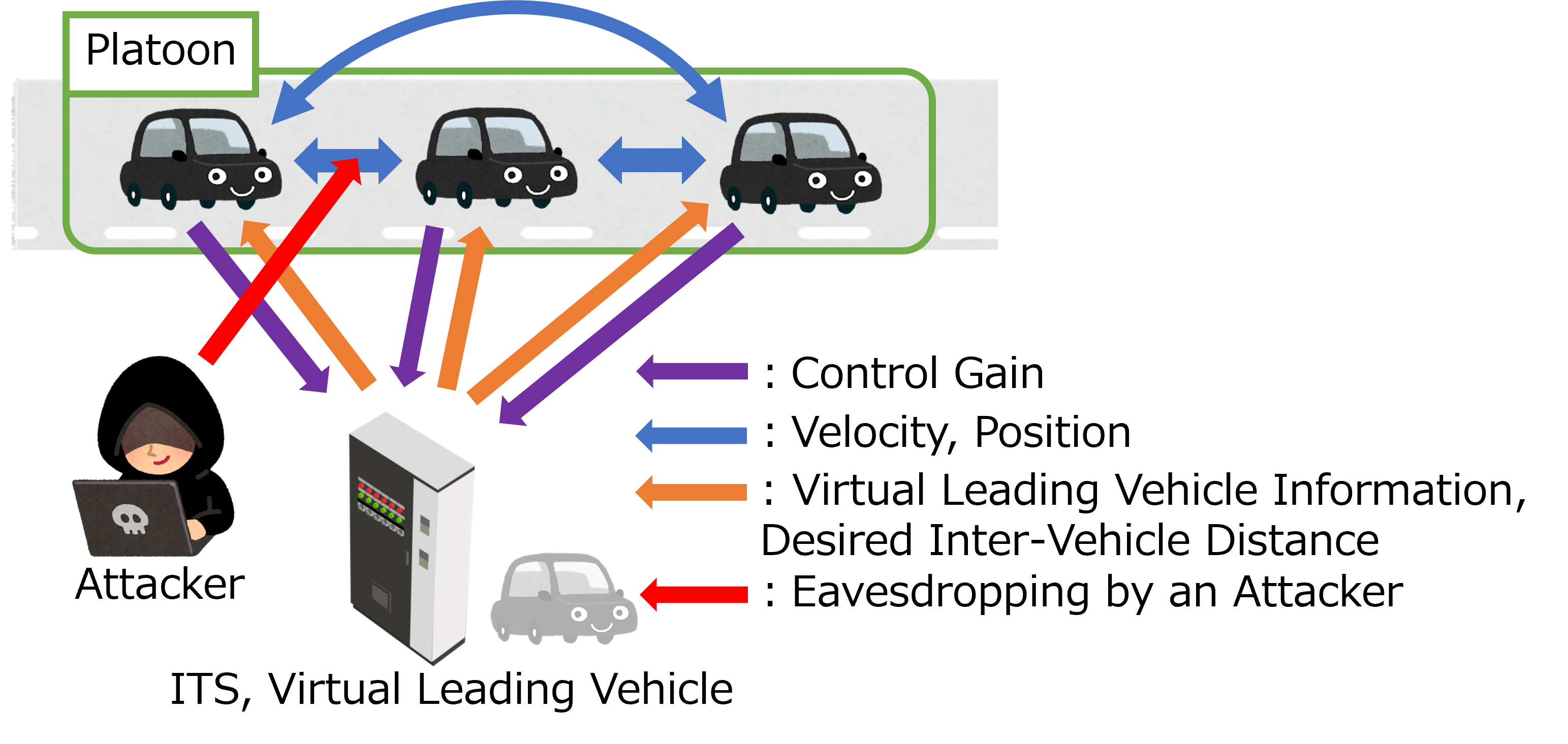}
\caption{System model of the ITS-based vehicle platoon, showing V2V communication among the in-platoon vehicles, V2X communication between the platoon and the ITS, and an eavesdropper monitoring the communication.}
\label{fig:ITS}
\end{figure}

In this study, we consider velocity and inter-vehicle distance control in a platoon within an ITS, as shown in Fig.~\ref{fig:ITS}. A platoon consisting of \( N \) vehicles (\( i=1,2,\dots,N \)) equipped with CACC regulates its velocity based on information received from within the platoon, including velocity and position data, as well as from the ITS, which provides the velocity and position of the virtual leading vehicle along with the target inter-vehicle distances. Each vehicle in the platoon transmits its control gain information to the ITS and receives processed values computed using the control gain information, virtual leading vehicle data, and target inter-vehicle distances.

In this study, to prevent an eavesdropper from fully estimating the state of the platoon system by eavesdropping on any single vehicle, the target inter-vehicle distance between each vehicle and the virtual leading vehicle is designated as private information. The goal is to prevent the estimation of this target inter-vehicle distance from the information accessible to an eavesdropper.

In platoon control, the frequency of V2X communication between the ITS and the vehicles is generally lower than the frequency of V2V communication within the platoon, as V2X communication is primarily utilized when the target inter-vehicle distances are updated. Consequently, when applying encryption for privacy protection, the encryption strength for V2X communication cannot necessarily be extended to V2V communication. Therefore, we assume that an attacker eavesdrops on V2V communication, estimates the platoon state, and launches a data spoofing attack.

To counter eavesdropping attacks on V2V communication, we propose a platoon control algorithm that separates eavesdroppable information from protected information.
For this separation, we employ state decomposition. State decomposition \cite{PPACSD,PPRC} is a technique in average consensus-forming multi-agent systems whereby each agent's state is split into an ``exchange'' component and an ``internal computation'' component, preventing any eavesdropper from estimating the full state of a particular agent. The technique has also been extended to dynamic average consensus and applied to multi-robot formation control \cite{PPDAC}. This paper proposes a new state decomposition technique for the formation control in Definition~\ref{def:platoon}.

The proposed state decomposition technique divides each agent \( i \) into two sub-agents, \( i_\alpha \) and \( i_\beta \), to achieve privacy preservation by preventing an external eavesdropper from estimating the target states. The sub-agent \( i_\alpha \) serves as the main sub-agent, which exchanges information with other agents, while the sub-agent \( i_\beta \) is a virtual sub-agent, communicating only with the main sub-agent. The states associated with the superscript \( \alpha \) correspond to the main sub-agent, while those with the superscript \( \beta \) correspond to the virtual sub-agent. In the context of platoon control, the state \( x_i^\alpha(t)\in\mathbb{R} \) is assumed to be used for V2V communication among vehicles, whereas \( x_i^\beta(t)\in\mathbb{R} \) represents the actual vehicle state. Following the same rule, \(v_i(t), v_j(t),\) and \(R_{iL}\) are also split into sub-agents \(i_\alpha\) and \(i_\beta\).

The information accessible to an attacker who can eavesdrop on any single vehicle in the platoon is denoted as \( I_e(t) \), while the inaccessible information is denoted as \( I_p(t) \), defined as follows:
\begin{eqnarray}
\hspace{-4ex}
I_e(t)&=&\left\{v_L(t), v_i^\alpha(t), v_j^\alpha(t), x_L(t), x_i^\alpha(t), x_j^\alpha(t), R_{i j}^\alpha,\right.\nonumber\\
&&\left.\;g_1, g_2, g_3, a_{i j}\right\}_{j \in \mathcal{N}_i}, \label{Ie}\\
\hspace{-4ex}
I_p(t)&=&\left\{v_i^\beta(t), x_i^\beta(t), R_{i L}^\alpha, R_{i L}^\beta\right\}_{j \in \mathcal{N}_i}\label{Ip}
\end{eqnarray}
where \( I_e(t) \) represents information accessible to the attacker via V2V communication, while the elements of \( I_p(t) \) that are shared between the ITS and the platoon via V2X communication are encrypted. Using state decomposition, we construct a platoon control algorithm that achieves information separation as described in \eqref{Ie} and \eqref{Ip}.

\subsection{Proposed method}

This section describes the privacy-preserving platoon control based on information separation and encryption. V2X communication is encrypted using the ElGamal encryption scheme, which is homomorphic with respect to multiplication. To counter eavesdropping attacks on V2V communication, where encryption is challenging, we construct a platoon control algorithm based on state decomposition to achieve the information separation defined in \eqref{Ie} and \eqref{Ip}.

We apply state decomposition to the system equations \eqref{platoon1} and \eqref{platoon2}. To prevent estimation of the target inter-vehicle distance state \( R_{iL} \), we introduce a dummy target inter-vehicle distance state \( R_{iL}^\alpha \) and a value \( R_{iL}^\beta \) that retains the same value as \( R_{iL} \). Accordingly, the pairwise target distances used in the externally shared subsystem are generated consistently from the dummy targets as \( R_{ij}^\alpha=R_{iL}^\alpha-R_{jL}^\alpha \). The state update equations after state decomposition are given as follows:
\begin{align}
\dot{x}_i^\alpha(t) =&v_i^\alpha(t),\label{xa}\\
\dot{v}_i^\alpha(t) =&  - \sum_{j \in \mathcal{N}_i} a_{i j}\left[g_1\left(v_i^\alpha(t)-v_j^\alpha(t)\right)+\left(x_i^\alpha(t)-x_j^\alpha(t)+R_{i j}^\alpha\right)\right] \nonumber \\
& -g_2 \left[\left(x_i^\alpha(t)-x_L(t)+R_{i L}^\alpha\right)+g_3\left(v_i^\alpha(t)-v_L(t)\right)\right] \nonumber \\
&- g_1\left(v_i^\alpha(t)-v_i^\beta(t)\right) -\left(x_i^\alpha(t)-x_i^\beta(t)+R_{i L}^\alpha-R_{i L}^\beta\right),\label{va}\\
\dot{x}_i^\beta(t) = &v_i^\beta(t),\label{xb}\\
\dot{v}_i^\beta(t) = & -g_2 \left[\left(x_i^\beta(t)-x_L(t)+R_{i L}^\beta\right)+g_3\left(v_i^\beta(t)-v_L(t)\right)\right]\nonumber \\
&-g_1\left(v_i^\beta(t)-v_i^\alpha(t)\right) -\left(x_i^\beta(t)-x_i^\alpha(t)+R_{i L}^\beta-R_{i L}^\alpha\right),\label{vb}
\end{align}
where, since \( \dot{v}_i^\alpha(t)=u_i^\alpha(t) \) and \( \dot{v}_i^\beta(t)=u_i^\beta(t) \) by \eqref{model}, the corresponding control inputs \( u_i^\alpha(t) \) and \( u_i^\beta(t) \) are given directly by the right-hand sides of \eqref{va} and \eqref{vb}, respectively. Here, \( R_{iL}^\beta \) is set as the target inter-vehicle distance before state decomposition, while \( R_{iL}^\alpha \) can take any real value.

In V2X communication between the ITS and platoon vehicles, each vehicle transmits control gain information to the ITS. The ITS multiplies the received control gain by the target inter-vehicle distance information and sends the result back to the vehicles. If the states \( x_L(0)-R_{i L}^\alpha \) and \( x_L(0)-R_{i L}^\beta \) are estimated, the target inter-vehicle distance states \( R_{iL}^\alpha \) and \( R_{iL}^\beta \) can be deduced from the eavesdropped information in \eqref{Ie}. Therefore, we apply encryption to prevent the estimation of \( x_L(0)-R_{i L}^\alpha \) and \( x_L(0)-R_{i L}^\beta \).
From \eqref{va} and \eqref{vb}, the set of information inaccessible to an attacker who can eavesdrop on any single vehicle is defined as:
\begin{eqnarray*}
\hspace{-6ex}&&\tilde{I}_p(t)=\left\{v_i^\beta(t), x_i^\beta(t),x_L(0)-R_{i L}^\alpha, x_L(0)-R_{i L}^\beta\right\}_{j \in \mathcal{N}_i}.
\end{eqnarray*}
Since \(x_{L}(0)\) belongs to \(I_{e}(t)\), an attacker's ability to eavesdrop \(x_{L}(0) - R_{iL}^{\alpha}\) and \(x_{L}(0) - R_{iL}^{\beta}\) is equivalent to eavesdropping \(R_{iL}^{\alpha}\) and \(R_{iL}^{\beta}\). Hence, the meaning of the inaccessible information in \(I_{p}(t)\) and \(\tilde{I}_{p}(t)\) remains unchanged.

\begin{figure}[t]
\centering
\includegraphics[width=\columnwidth]{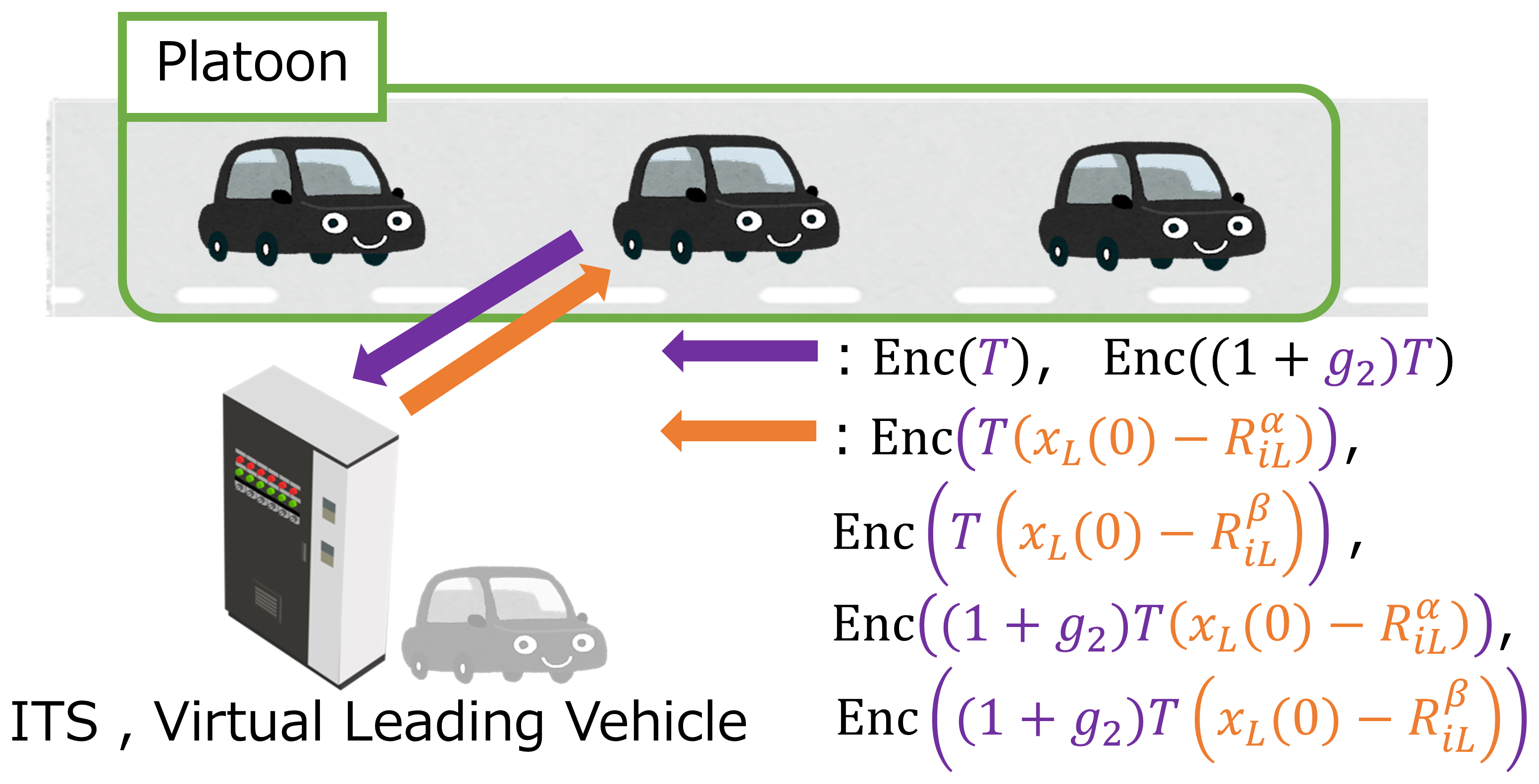}
\caption{Encryption of communication between the ITS and the in-platoon vehicles.}
\label{fig:EncITS}
\end{figure}

For V2X communication between the ITS and platoon vehicles, encryption is applied to \( x_L(0)-R_{i L}^\alpha \) and \( x_L(0)-R_{i L}^\beta \) in \( \tilde{I}_p(t) \).
As shown in Fig.~\ref{fig:EncITS}, ElGamal encryption is applied to V2X communication between the ITS and the in-platoon vehicles, enabling computations utilizing its homomorphic properties. When applying ElGamal encryption, equations \eqref{va} and \eqref{vb} are discretized using forward Euler at sampling time $T$ and their $k$th time representations are given by
\begin{align}
v_i^\alpha(k+1) &  = v_i^\alpha(k) -T \sum_{j \in \mathcal{N}_i} a_{i j} R_{i j}^\alpha   \nonumber \\
& -T \sum_{j \in \mathcal{N}_i} a_{i j}\left[g_1(v_i^\alpha(k)-v_j^\alpha(k))+(x_i^\alpha(k)-x_j^\alpha(k))\right] \nonumber \\
& -g_2 T(x_i^\alpha(k)+g_3 v_i^\alpha(k))  +g_2(k T+g_3) T v_L(0) \nonumber \\
& -g_1 T(v_i^\alpha(k)-v_i^\beta(k)) -T(x_i^\alpha(k)-x_i^\beta(k)) \nonumber  \\
& +(1+g_2) T(x_L(0)-R_{i L}^\alpha)  -T(x_L(0)-R_{i L}^\beta),\label{vaEl_d}
\\
v_i^\beta(k+1) & = v_i^\beta(k) -g_2 T\left(x_i^\beta(k)+g_3 v_i^\beta(k)\right)  +g_2(k T+g_3) T v_L(0) \nonumber \\
& -g_1 T\left(v_i^\beta(k)-v_i^\alpha(k)\right)  -T\left(x_i^\beta(k)-x_i^\alpha(k)\right) \nonumber \\
& +(1+g_2) T\left(x_L(0)-R_{i L}^\beta\right) -T\left(x_L(0)-R_{i L}^\alpha\right).\label{vbEl_d}
\end{align}
In equations \eqref{vaEl_d} and \eqref{vbEl_d}, the in-platoon vehicles send the encrypted control gains \( \operatorname{Enc}(k_p, T) \) and \( \operatorname{Enc}(k_p, (1+g_2) T) \) to the ITS. Using the homomorphic property of ElGamal encryption, the ITS computes, for each gain \( c\in\{T,(1+g_2)T\} \) and each target \( R_{iL}^s \) with \( s\in\{\alpha,\beta\} \),
\begin{equation*}
\begin{aligned}
\operatorname{Enc}\left(k_p, c\left(x_L(0)-R_{i L}^s\right)\right) = \operatorname{Enc}\left(k_p, c\right) \operatorname{Enc}\left(k_p, x_L(0)-R_{i L}^s\right),
\end{aligned}\label{EncGeneral}
\end{equation*}
which covers all four combinations required in \eqref{vaEl_d} and \eqref{vbEl_d}. The four resulting ciphertexts are transmitted to the in-platoon vehicles, which then decrypt the received ciphertexts. Since ElGamal decryption is exact, as shown by \eqref{DecExact}, \( \operatorname{Dec}(k_s,\operatorname{Enc}(k_p, c(x_L(0)-R_{iL}^s)))=c(x_L(0)-R_{iL}^s) \) for each \( c\in\{T,(1+g_2)T\} \) and \( s\in\{\alpha,\beta\} \). Substituting these decrypted values for the corresponding plaintext terms in \eqref{vaEl_d} and \eqref{vbEl_d} shows that the in-platoon vehicles recover exactly equations \eqref{va} and \eqref{vb}.

\subsection{Verification of vehicle platoon stability}\label{sec:stability}
In this section, we verify whether the platoon system with state decomposition satisfies exponential stability. The state-space representation of the continuous-time platoon system after state decomposition is given by:
\begin{equation}
\dot{\eta}(t)=\tilde{A}_c \eta(t),\label{constate}
\end{equation}
where
\begin{equation}
\tilde{A}_c=\left[\begin{array}{cc}
\mathbf{0} & \mathbf{I} \\
-P_3 & -P_4
\end{array}\right]\in\mathbb{R}^{4N\times 4N}, \nonumber
\end{equation}
\begin{equation}
P_3=\left[\begin{array}{cc}
\mathbf{L}+(1+g_2) \mathbf{I} & -\mathbf{I} \\
-\mathbf{I} & (1+g_2) \mathbf{I}
\end{array}\right]\in\mathbb{R}^{2N\times 2N},\nonumber
\end{equation}
\begin{equation}
P_4=\left[\begin{array}{cc}
g_1 \mathbf{L}+(g_1+g_2 g_3) \mathbf{I} & -g_1 \mathbf{I} \\
-g_1 \mathbf{I} & (g_1+g_2 g_3) \mathbf{I}
\end{array}\right]\in\mathbb{R}^{2N\times 2N},\nonumber
\end{equation}
\begin{equation}
\tilde{v}_i^\alpha(t)=v_i^\alpha(t)-v_L(t)\in\mathbb{R}, \quad \tilde{v}_i^\beta(t)=v_i^\beta(t)-v_L(t)\in\mathbb{R},\nonumber
\end{equation}
\begin{equation}
\begin{aligned}
\tilde{x}_i^\alpha(t) &= x_i^\alpha(t) - x_L(t) + R_{i L}^\alpha\in\mathbb{R}, \nonumber\\
\tilde{x}_i^\beta(t) &= x_i^\beta(t) - x_L(t) + R_{i L}^\beta\in\mathbb{R}, \nonumber
\end{aligned}
\end{equation}
for each \( i=1,2,\dots,N \). The corresponding stacked vectors are
\begin{equation}
\begin{aligned}
\tilde{x}^{s}(t) &= \left[\begin{array}{lll}
\tilde{x}_1^{s}(t) & \cdots & \tilde{x}_N^{s}(t)
\end{array}\right]^\top\in\mathbb{R}^{N},\nonumber\\
\tilde{v}^{s}(t) &= \left[\begin{array}{lll}
\tilde{v}_1^{s}(t) & \cdots & \tilde{v}_N^{s}(t)
\end{array}\right]^\top\in\mathbb{R}^{N}\nonumber
\end{aligned}
\end{equation}
for \( s\in\{\alpha,\beta\} \), and
\begin{equation}
\eta(t)=\left[\begin{array}{llll}
\tilde{x}^{\alpha}(t)^\top & \tilde{x}^{\beta}(t)^\top & \tilde{v}^{\alpha}(t)^\top & \tilde{v}^{\beta}(t)^\top
\end{array}\right]^\top\in\mathbb{R}^{4N}.\nonumber
\end{equation}
Since the communication graph is undirected, the Laplacian matrix satisfies \(0\preceq \mathbf{L} = \mathbf{L}^\top \in\mathbb{R}^{N\times N} \), and hence \( P_3 = P_3^\top\in\mathbb{R}^{2N\times 2N} \) and \( P_4 = P_4^\top\in\mathbb{R}^{2N\times 2N} \) hold.

\begin{theorem}\label{thm:stability}
Let \( g_1>0 \), \( g_2>0 \), and \( g_3>0 \), and let the communication graph be undirected. Then the decomposed platoon system \eqref{constate} is exponentially stable at the origin, so that the platoon formed by \eqref{xa}--\eqref{vb} satisfies Definition~\ref{def:platoon} with the true target inter-vehicle distances \( R_{iL}=R_{iL}^\beta \).
\end{theorem}

\begin{proof}
We first show that \( P_3 \) and \( P_4 \) are positive definite. By the Schur complement theorem, the condition \( P_3\succ 0 \) is equivalent to:
\begin{equation}
(1+g_2) \mathbf{I}\succ0, \quad \mathbf{L}+\frac{g_2^2+2 g_2}{1+g_2} \mathbf{I}\succ0.\label{ScP3}
\end{equation}
Likewise, \( P_4\succ 0 \) is equivalent to:
\begin{equation}
(g_1+g_2g_3) \mathbf{I}\succ0, \quad g_1 \mathbf{L}+\frac{2 g_1g_2g_3+g_2^2 g_3^2}{g_1+g_2g_3} \mathbf{I}\succ0.\label{ScP4}
\end{equation}
Since \( g_1 > 0 \), \( g_2 > 0 \), \( g_3 > 0 \), and \( \mathbf{L} \succeq 0 \), both conditions \eqref{ScP3} and \eqref{ScP4} are satisfied, and thus \( P_3 \succ 0 \) and \( P_4 \succ 0 \) hold.

To verify stability, we examine whether the following Lyapunov inequality holds for the matrix \( \tilde{A}_c \):
\begin{equation}
\tilde{A}_c^\top P+P \tilde{A}_c\prec0.\label{contlyapin}
\end{equation}
Following Lemma~\ref{lem:lyap}, we define the Lyapunov matrix \( P \) using a scalar parameter \( \varepsilon \) satisfying
\begin{equation}
0<\varepsilon<\lambda_{\min }\left( P_4  \right)\label{epsrange}
\end{equation}
as:
\begin{equation}
P=\left[\begin{array}{cc}
P_3 + \varepsilon P_4 & \varepsilon \mathbf{I} \\
\varepsilon \mathbf{I} & \mathbf{I}
\end{array}\right].\label{contlyapP}
\end{equation}
Note that such \( \varepsilon \) always exists because \( P_4\succ 0 \) implies \( \lambda_{\min }\left( P_4 \right)>0 \). By the Schur complement theorem, \( P\succ 0 \) is equivalent to:
\begin{equation}
P_3 + \varepsilon P_4 - \varepsilon^2 \mathbf{I} = P_3 + \varepsilon \left( P_4 - \varepsilon \mathbf{I} \right) \succ 0.\label{Ppos}
\end{equation}
Under \eqref{epsrange}, \( P_4 - \varepsilon \mathbf{I} \succ 0 \) holds, and together with \( P_3\succ0 \), condition \eqref{Ppos} is satisfied. Hence, \( P\succ0 \).

Substituting \eqref{contlyapP} into the left-hand side of \eqref{contlyapin} and using \( P_3 = P_3^\top \) and \( P_4 = P_4^\top\), we obtain:
\begin{equation}
\tilde{A}_c^\top P+P \tilde{A}_c=\left[\begin{array}{cc}
-2\varepsilon P_3 & \mathbf{0} \\
\mathbf{0} & 2\left(\varepsilon \mathbf{I} - P_4\right)
\end{array}\right].\label{lyapblock}
\end{equation}
Since the right-hand side of \eqref{lyapblock} is block diagonal, \eqref{contlyapin} holds if and only if \( -2\varepsilon P_3\prec0 \) and \( \varepsilon \mathbf{I} - P_4\prec0 \). The former follows from \( \varepsilon>0 \) and \( P_3\succ0 \), and the latter from \eqref{epsrange}. Therefore, the Lyapunov inequality \eqref{contlyapin} holds with \( P\succ 0 \), and the quadratic Lyapunov function \( V(\eta(t))=\eta(t)^\top P \eta(t) \) guarantees that the system \eqref{constate} is exponentially stable at the origin.
\end{proof}

Since \( \tilde{A}_c \) is Hurwitz, the eigenvalues of the exactly discretized system matrix \( e^{\tilde{A}_c T} \) lie inside the unit circle for any sampling time \( T>0 \), and the forward-Euler discretization employed in \eqref{vaEl_d} and \eqref{vbEl_d} also preserves exponential stability for sufficiently small \( T \).

\subsection{Verification of privacy-preserving performance}\label{sec:privacy}

In this section, we examine whether an external attacker can eavesdrop on any single vehicle within the platoon and determine if the target inter-vehicle distance can be estimated. The privacy-preserving robust consensus control proposed in previous studies \cite{PPRC} focuses on the platoon following the average of target values, whereas this study aims to achieve platoon formation for each vehicle as defined in Definition~\ref{def:platoon}. Consequently, the evaluation of privacy-preserving performance after decomposition does not follow the methodology used in previous research.

We assume that an eavesdropper eavesdrops information from any single vehicle within the platoon and verify whether the true target inter-vehicle distance state \( R_{i L}^\beta = R_{iL} \) remains protected. Specifically, we consider a scenario where the eavesdropper constructs a disturbance estimation observer to estimate the states \( x_L(0)-R_{i L}^\alpha \) and \( x_L(0)-R_{i L}^\beta \) using the eavesdropped information in \eqref{Ie}. We then verify the undetectability of these states when constructing the observer.

Based on \eqref{Ie} and \( \tilde{I}_p(t) \), the state-space representation of the augmented system, where \( x_L(0)-R_{i L}^\alpha \) and \( x_L(0)-R_{i L}^\beta \) are treated as unknown inputs, is given by:
\begin{equation*}
\left\{
\begin{array}{l}
\dot{z}(t)=\hat{A} z(t)+\hat{B} u_o(t),\\
y_o(t)=\hat{C} z(t),
\end{array}
\right.
\end{equation*}
where
\begin{align*}
\hat{A} &=
\begin{bmatrix}
A_o & D_o \\
\mathbf{0} & \mathbf{0}
\end{bmatrix}\in\mathbb{R}^{6\times6}, \quad
\hat{C} =
\begin{bmatrix}
C_o & \mathbf{0}
\end{bmatrix}\in\mathbb{R}^{2\times 6}, \\
\hat{B} &=
\begin{bmatrix}
B_o \\
\mathbf{0}
\end{bmatrix}\in\mathbb{R}^{6\times5},\quad
A_o=\left[\begin{array}{ll}
A_{o 1} & A_{o 2} \\
A_{o 3} & A_{o 4}
\end{array}\right]\in\mathbb{R}^{4\times4},\\
A_{o1} &=
\begin{bmatrix}
-\left(1 + \sum\limits_{j \in \mathcal{N}_i} a_{i j}\right) g_1 -  g_2 g_3 &  g_1 \\
g_1 & - g_1 -  g_2g_3
\end{bmatrix},\\
A_{o2}& =
\begin{bmatrix}
-\left(1+\sum\limits_{j \in \mathcal{N}_i} a_{i j}\right)-g_2  & 1 \\
1 & -(g_2+1)
\end{bmatrix},\\
A_{o 3}&= \mathbf{I}, \quad A_{o 4}=\mathbf{0},\quad
D_o =
\begin{bmatrix}
g_2+1 & -1 \\
-1 & g_2+1 \\
0 & 0 \\
0 & 0
\end{bmatrix}, \quad
C_o =
\begin{bmatrix}
1 & 0 & 0 & 0 \\
0 & 0 & 1 & 0
\end{bmatrix},
\\
z(t)&=\left[\begin{array}{ll}
x_o^\top(t) & d^\top(t)
\end{array}\right]^\top\in\mathbb{R}^{6},
\\
x_o(t)&=\left[\begin{array}{llll}
v_i^\alpha(t) & v_i^\beta(t) & x_i^\alpha(t) & x_i^\beta(t)
\end{array}\right]^\top,
\\
d(t)&=\left[x_L(0)-R_{i L}^\alpha \quad x_L(0)-R_{i L}^\beta\right]^\top,
\\
u_o(t)&=\left[\begin{array}{lllll}
v_L(t) & v_j^\alpha(t) & x_L(t) & x_j^\alpha(t) & R_{i j}^\alpha
\end{array}\right]^\top.
\end{align*}
$B_o$ is omitted because it is not required for the privacy analysis.
Using the state-space representation of the augmented system, a disturbance estimation observer is constructed to estimate the unknown disturbance states \( x_L(0)-R_{i L}^\alpha \) and \( x_L(0)-R_{i L}^\beta \). Let \( \hat{z}(t) \) and \( L \) be the estimate of \( z(t) \) and the observer gain matrix. Consider the case where the estimation error \( e(t)=z(t)-\hat{z}(t) \) of the disturbance observer satisfies:
\begin{equation*}
\dot{e}(t)=(\hat{A}-L \hat{C}) e(t).
\end{equation*}

\begin{theorem}\label{thm:privacy}
The pair \( (\hat{C},\hat{A}) \) is undetectable. Consequently, no disturbance estimation observer of the above form, for any observer gain matrix \( L \) and any initial estimation error, can asymptotically estimate the true target inter-vehicle distance \( R_{iL}^\beta = R_{iL} \) of the eavesdropped vehicle.
\end{theorem}

\begin{proof}
Define the vector
\begin{equation*}
w=\left[\begin{array}{llllll}
0 & 0 & 0 & 1 & 0 & 1
\end{array}\right]^\top,\label{unobsvec}
\end{equation*}
whose nonzero entries correspond to \( x_i^\beta(t) \) and \( x_L(0)-R_{iL}^\beta \) in \( z(t) \). Direct calculation yields \( \hat{A} w=\mathbf{0} \) and \( \hat{C} w=\mathbf{0} \), and hence
\begin{equation*}
(\hat{A}-L \hat{C}) w=\mathbf{0}
\end{equation*}
holds for any observer gain matrix \( L \). That is, \( \hat{A}-L \hat{C} \) always has the eigenvalue \( 0 \) associated with the eigenvector \( w \), and this eigenvalue cannot be altered by adjusting \( L \). Since the eigenvalue \( 0 \) lies on the imaginary axis, the matrix \( \hat{A}-L \hat{C} \) cannot be made asymptotically stable, and the pair \( (\hat{C}, \hat{A}) \) is undetectable.

Consequently, the component of the estimation error \( e(t) \) along \( w \) never decays: for any initial error \( e(0) \), the eavesdropper cannot distinguish the true pair \( \left(x_i^\beta(t),\, x_L(0)-R_{iL}^\beta\right) \) from the shifted pair \( \left(x_i^\beta(t)+c,\, x_L(0)-R_{iL}^\beta+c\right) \) for an arbitrary constant \( c \). Since the initial state \( x_i^\beta(0) \) is unknown to the eavesdropper, neither \( x_i^\beta(t) \) nor \( x_L(0)-R_{iL}^\beta \) can be estimated individually. Since \( x_L(0) \) belongs to \( I_e(t) \), this ensures that the true target inter-vehicle distance \( R_{iL}^\beta=R_{iL} \) remains protected from eavesdropping.
\end{proof}

\begin{remark}\label{rem:remaining}
Theorem~\ref{thm:privacy} guarantees the protection of \( x_i^\beta(t) \) and \( R_{iL}^\beta \), whereas the remaining components \( v_i^\beta(t) \) and \( x_L(0)-R_{iL}^\alpha \) do not belong to the unobservable subspace spanned by \( w \) and may be asymptotically estimated by the observer. However, this does not compromise the privacy objective in Section~\ref{sec:problem}. \( R_{iL}^\alpha \) is a dummy value that can be chosen arbitrarily and independently of the true target inter-vehicle distance, and \( v_i^\beta(t) \) converges to the leader velocity \( v_L(t) \in I_e(t) \) by the exponential stability shown in Theorem~\ref{thm:stability}. Hence, the private information protected by the proposed method is the target inter-vehicle distance \( R_{iL} = R_{iL}^\beta \).
\end{remark}

\section{Numerical Experiments}\label{sec:numerical}
In the numerical experiments, we consider a platoon consisting of four follower vehicles (\( i=1,2,3,4 \)) and one virtual leading vehicle, and evaluate the platoon velocity response and inter-vehicle distance response when the proposed state decomposition mechanism and ElGamal encryption are applied. The numerical simulations were conducted using MATLAB R2022b.

The four vehicles form a fully connected communication graph, with every edge weight set to \( a_{ij}=0.1 \). Each vehicle also receives information directly from the virtual leading vehicle, corresponding to \( g_2=3 \) for all \( i \). The control gains are set to \( g_1=0.1 \) and \( g_3=1.5 \), and the sampling time is \( T=0.1 \). The virtual leading vehicle moves at a constant reference velocity \( v_L=30 \).

The externally shared target inter-vehicle distances are held fixed throughout the simulation at \( R_{1L}^\alpha=9 \), \( R_{2L}^\alpha=15 \), \( R_{3L}^\alpha=19 \), and \( R_{4L}^\alpha=30 \). The internal computation target inter-vehicle distances \( R_{iL}^\beta \), which correspond to the true target values, are initially set to \( R_{1L}^\beta=4 \), \( R_{2L}^\beta=11 \), \( R_{3L}^\beta=16 \), and \( R_{4L}^\beta=25 \), and are changed at time step \( k=80 \), out of \( l=150 \) simulation steps in total, to \( R_{1L}^\beta=5 \), \( R_{2L}^\beta=9 \), \( R_{3L}^\beta=13 \), and \( R_{4L}^\beta=20 \). The prime number \( p \) used in ElGamal encryption for communication between the ITS and the in-platoon vehicles was set to 1,299,709. Since ElGamal encryption operates over the integer residue class \( \mathbb{Z}_p \), each real valued plaintext, namely the control gains \( T \) and \( (1+g_2)T \), and the values \( x_L(0)-R_{iL}^\alpha \) and \( x_L(0)-R_{iL}^\beta \), is scaled by a factor of 100 and rounded to the nearest integer before encryption, and the decrypted result is divided by 100 to recover the corresponding real value.

\begin{figure}[t]
\centering
\includegraphics[width=\columnwidth]{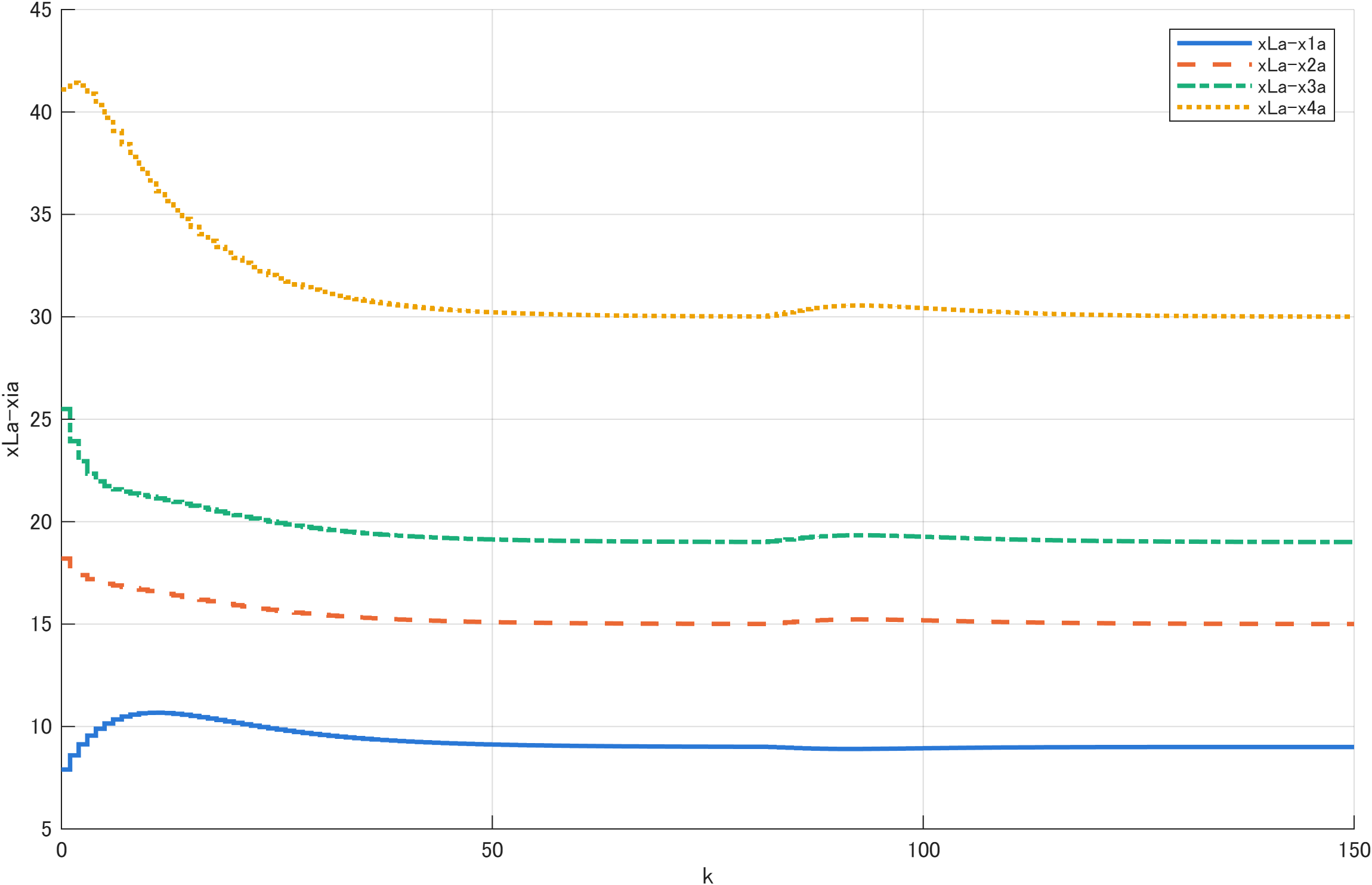}
\caption{Response of the externally shared inter-vehicle distance \( x_L^\alpha(k)-x_i^\alpha(k) \).}
\label{xla}
\end{figure}

\begin{figure}[t]
\centering
\includegraphics[width=\columnwidth]{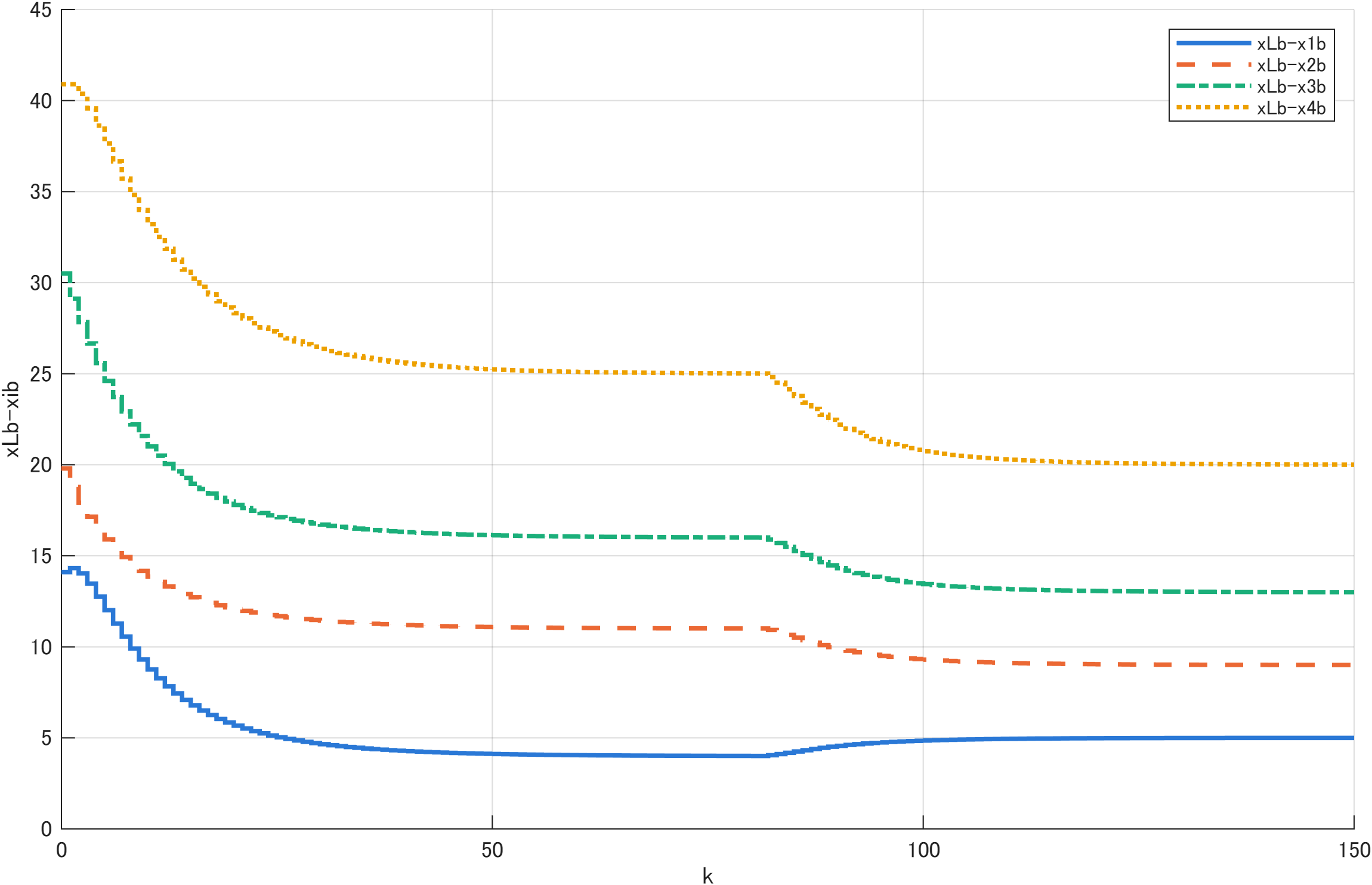}
\caption{Response of the internal computation inter-vehicle distance \( x_L^\beta(k)-x_i^\beta(k) \).}
\label{xlb}
\end{figure}

\begin{figure}[t]
\centering
\includegraphics[width=\columnwidth]{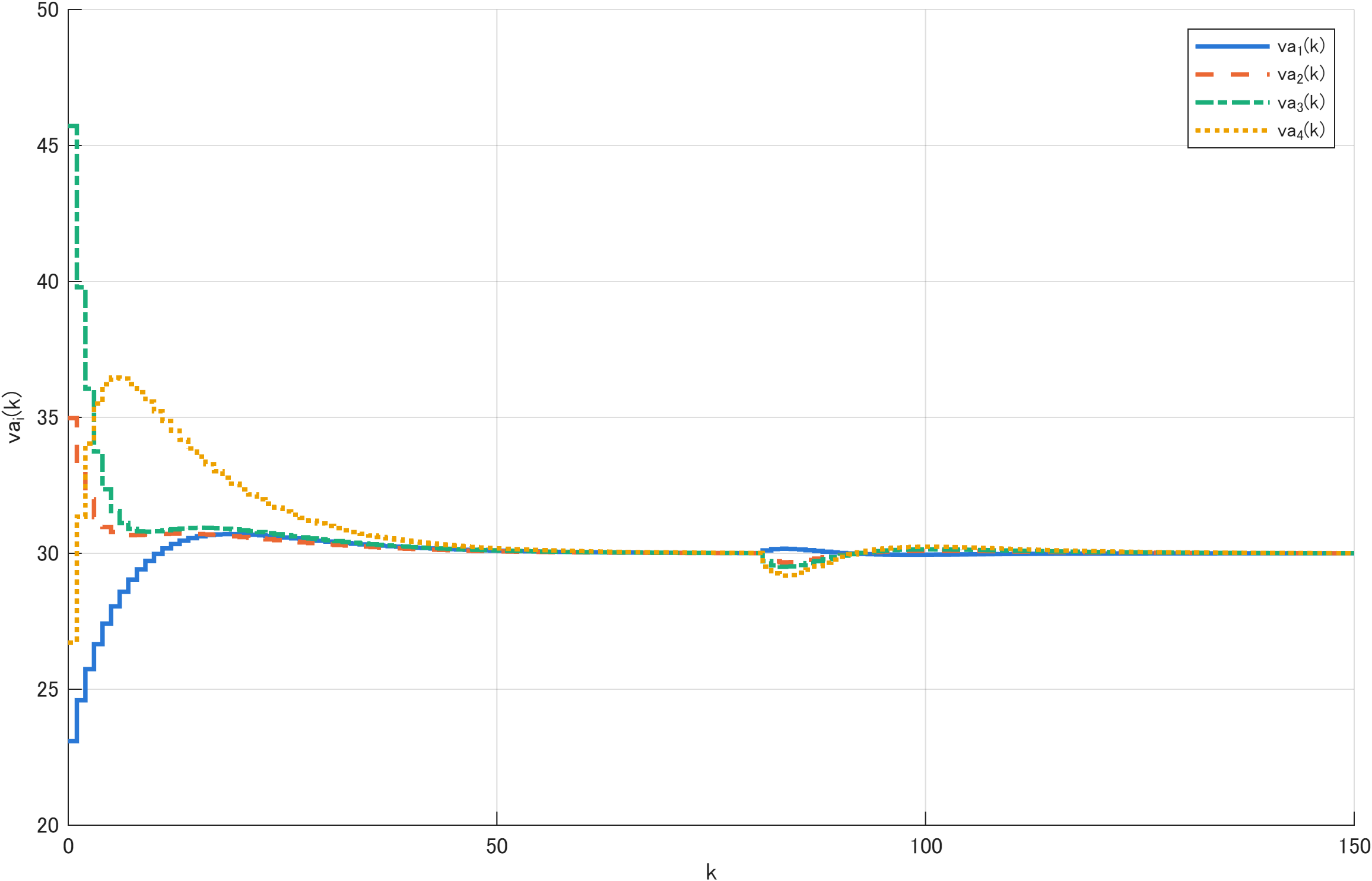}
\caption{Response of the externally shared velocity \( v_i^\alpha(k) \).}
\label{dva}
\end{figure}

\begin{figure}[t]
\centering
\includegraphics[width=\columnwidth]{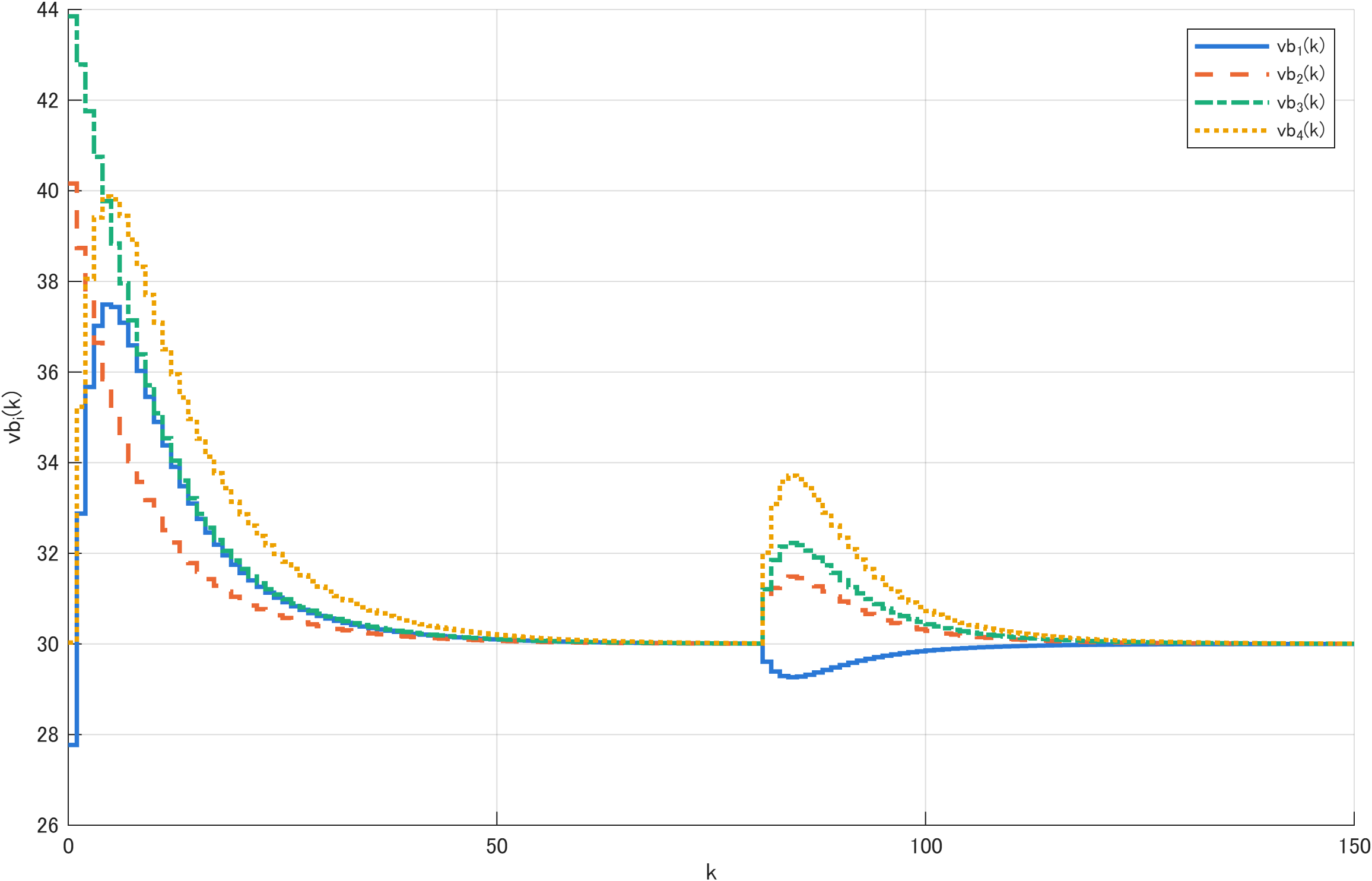}
\caption{Response of the internal computation velocity \( v_i^\beta(k) \).}
\label{dvb}
\end{figure}

The responses of the externally shared inter-vehicle distance \( x_L^\alpha(k)-x_i^\alpha(k) \), the internal computation inter-vehicle distance \( x_L^\beta(k)-x_i^\beta(k) \), the externally shared velocity \( v_i^\alpha(k) \), and the internal computation velocity \( v_i^\beta(k) \) are shown in Figs.~\ref{xla}, \ref{xlb}, \ref{dva}, and \ref{dvb}, respectively. From these figures, it is confirmed that the inter-vehicle distances converge to their respective target values, and each vehicle's velocity converges to the virtual leading vehicle's velocity. Even after the modification of the target inter-vehicle distance at \( k=80 \), the inter-vehicle distances successfully converge to their updated values.

Since the externally shared (\( \alpha \)) and internally computed (\( \beta \)) subsystems are dynamically coupled through the cross terms in \eqref{va} and \eqref{vb}, the change in the true target \( R_{iL}^\beta \) at \( k=80 \) also produces a small, transient perturbation in the externally shared responses \( x_L^\alpha(k)-x_i^\alpha(k) \) and \( v_i^\alpha(k) \) (Figs.~\ref{xla} and \ref{dva}), even though the externally shared target \( R_{iL}^\alpha \) itself is held fixed throughout. Consequently, an eavesdropper monitoring only the V2V communication may notice, from the timing of this transient, that the internal target has been changed. This observation does not, however, reveal the value of the new target. The undetectability result in Theorem~\ref{thm:privacy} holds for any observer gain \( L \) and any initial estimation error, regardless of when or how \( R_{iL}^\beta \) changes, so the true target inter-vehicle distance itself remains protected. Since this undetectability guarantee is established algebraically for every possible observer construction, rather than demonstrated for one particular simulated observer, we consider the analytical proof in Section~\ref{sec:privacy} sufficient to establish the privacy claim, and we do not additionally simulate a specific eavesdropper's estimation attempt in this study.

\section{Conclusion}\label{sec:conclusion}
In this study, we have aimed to prevent an external attacker in an ITS environment utilizing V2X communication from estimating the target inter-vehicle distances of a platoon. To achieve this, we have developed a platoon control algorithm that encrypts communication between the ITS and in-platoon vehicles while ensuring information separation within V2V communication in the platoon.

We have proposed a privacy-preserving platoon control algorithm that achieves state decomposition for the control of two states, velocity and inter-vehicle distance, and applied ElGamal encryption to secure communication between the ITS and in-platoon vehicles. We also have proved the exponential stability of the platoon with state decomposition and the undetectability that prevents an eavesdropper from estimating the target inter-vehicle distance from the eavesdropped information. This privacy analysis assumes an eavesdropper who can access the information of any single vehicle in the platoon. Extending the analysis to eavesdroppers that collude across multiple vehicles remains a topic for future work.

Numerical experiments have been conducted to evaluate the velocity and inter-vehicle distance responses for a specific number of vehicles. The results have confirmed that the velocity and inter-vehicle distances successfully converged to the target states in the platoon.

\bmsubsection*{Author Contributions}

\textbf{Takeshi Hyodo:} conceptualization, methodology, software, validation, formal analysis, investigation, visualization, writing -- original draft. \textbf{Kenji Sawada:} conceptualization, methodology, formal analysis, supervision, project administration, funding acquisition, writing -- review and editing. \textbf{Yohei Watanabe:} methodology, formal analysis, writing -- review and editing. \textbf{Mitsugu Iwamoto:} methodology, supervision, funding acquisition, writing -- review and editing.

\bmsubsection*{Acknowledgments}

During the preparation of this manuscript, the authors used Claude (Anthropic) to assist with formatting the manuscript according to the journal template, resolving LaTeX errors, and adjusting the document layout. The authors reviewed the resulting manuscript and take full responsibility for its content.

\bmsubsection*{Conflicts of Interest}

The authors declare no conflicts of interest.

\bmsubsection*{Data Availability Statement}

The data that support the findings of this study are available from the corresponding author upon reasonable request. 

\bmsubsection*{ORCID}

\textit{Kenji Sawada} \url{https://orcid.org/0000-0001-8935-0434}

\textit{Yohei Watanabe} \url{https://orcid.org/0000-0003-4028-8603}

\textit{Mitsugu Iwamoto} \url{https://orcid.org/0000-0003-1092-8489}

\end{document}